\documentclass[11pt,a4paper]{article}
\usepackage{jheppub}
\usepackage[T1]{fontenc}
\usepackage{lmodern,amsmath,amssymb,booktabs,graphicx,microtype}
\usepackage[section]{placeins}
\usepackage{float}
\usepackage[numbers,sort&compress]{natbib}
\usepackage{hyperref}

\graphicspath{{figures/}}
\makeatletter
\gdef\@fpheader{\phantom{Prepared for submission to JHEP}}
\makeatother

\preprint{SMU-PHY-26-08} 

\title{Bayesian determination of effective field theory couplings for $T_{cc}^{+}$ decays}
\author[1]{Andreas Kirchner,}
\emailAdd{andreas.kirchner@duke.edu}
\author[1,2]{Jyotirmoy Roy}
\emailAdd{jyotirmoyr@smu.edu}
\affiliation[1]{Department of Physics, Duke University, Durham, NC 27708, USA }
\affiliation[2]{Department of Physics, Southern Methodist University, Dallas, TX 75275, USA}
\abstract{
We perform a Bayesian calibration on experimental data of the doubly charmed $T_{cc}^{+}$ constraining the Wilson coefficients of XEFT. The calibration is carried out for the $D^0D^0$ and $D^+D^0$ invariant-mass spectra measured by LHCb, considering both a fixed and a variable binding energy. The resulting mixing-angle distributions favors isospin $I=0$ for the $T_{cc}^{+}$. Performing a calibration including the binding mass as parameter we find it to be $0.541^{+0.184}_{-0.127}$ MeV with no change in the mixing-angle. We use the joint posterior to determine the contact and magnetic couplings and discuss their correlations and dependence on the calibration assumptions. In particular, the contact coefficients have order-one central values when expressed in a specified dimensionless normalization. We conclude by discussing the limitations of the leading-order extraction and its extension to the established next-to-leading-order strong-decay calculation.
}
\begin{document}

\maketitle

\section{Introduction}
The study of hadrons with a quark content beyond the conventional quark--antiquark and three-quark configurations provides a way to examine the dynamics of quantum chromodynamics (QCD) at low energies. A particularly interesting example is the doubly charmed $T_{cc}^{+}$, observed by the LHCb collaboration close to the $D^0D^{+*}$ threshold~\cite{LHCbObservation,LHCbStudy}. Its minimal quark content is $cc\bar u\bar d$. Since its mass lies close to the open-charm threshold, it is possible to describe its long-distance structure as a molecule of a pseudoscalar and a vector charm meson. Nonrelativistic effective field theories (EFTs) provide a systematic framework for studying such near-threshold states~\cite{GuoReview,XEFT}.

For the $T_{cc}^{+}$ this description involves two charge channels, $D^0D^{+*}$ and $D^+D^{0*}$, with different thresholds. Their relative contributions enter the decay amplitudes and therefore affect the distributions of the final-state charm mesons. The leading-order (LO) strong and electromagnetic decay distributions were calculated by Fleming, Hodges and Mehen~\cite{FHM}. The comparison with the LHCb data showed that these distributions can be described within a molecular framework. A coupled-channel analysis including three-body effects further demonstrated the importance of treating pion exchange and the finite $D^*$ width consistently for a precise determination of the complex pole~\cite{DuThreeBody}.

Additional information on the interaction can be obtained from lattice QCD. Near-physical-pion-mass calculations by Lyu et al.~\cite{LyuLattice} find an attractive isoscalar $D^*D$ interaction and a near-threshold virtual pole at the simulated masses. Relating these results to the physical charged system requires the treatment of mass extrapolation, isospin breaking and the open three-body channel. The decay spectra provide a complementary constraint at the physical masses.

In order to determine which parameters can be constrained by these spectra, we perform a Bayesian calibration of the LO decay model. This allows us to obtain distributions for the parameters and to study their correlations, including those arising from the normalization of the measured spectra. The role of prior assumptions in EFT parameter estimation has been discussed in Ref.~\cite{Wesolowski}. An important distinction is that uncertainties in parameters at a given EFT order do not, by themselves, quantify the uncertainty from omitted orders~\cite{Furnstahl}.

In this paper we compare calibrations with a fixed mass and with a variable positive binding energy. We then relate the extracted parameters to the  contact and magnetic couplings of the EFT. The theoretical framework is introduced in Section~\ref{sec:theory}. The calibration procedure, data selection and validation are discussed in Section~\ref{sec:bayes}, followed by the results in Section~\ref{sec:results}. Section~\ref{sec:conclusions} concludes the manuscript and discusses further extensions of this work.

\section{Theoretical framework}\label{sec:theory}
Our starting point is the LO effective theory of Ref.~\cite{FHM}, which describes the $T_{cc}^{+}$ as a shallow $S$-wave bound state of a pseudoscalar and a vector charm meson. The charm mesons are nonrelativistic and are collected in the isodoublets $H=(D^0,D^+)^T$ and $H^{*i}=(D^{0*i},D^{+*i})^T$, where $i$ labels the polarization of the vector meson. The LO Lagrangian is
\begin{align}
 \mathcal L_{\rm LO}={}&
 H^{*i\dagger}
 \left(
 i\partial_t+\frac{\nabla^2}{2}\mathsf M_{H^*}^{-1}
 -\delta^*
 \right)H^{*i}
 +
 H^\dagger
 \left(
 i\partial_t+\frac{\nabla^2}{2}\mathsf M_H^{-1}
 -\delta
 \right)H
 \nonumber\\
 &+
 \left[
 \frac{g}{f_\pi}H^\dagger(\partial^i\pi)H^{*i}
 +\frac12 H^\dagger\mu_D B^iH^{*i}
 +\mathrm{H.c.}
 \right]
 \nonumber\\
 &-
 C_0
 \bigl(H^{*iT}\tau_2H\bigr)^\dagger
 \bigl(H^{*iT}\tau_2H\bigr)
 -
 C_1
 \bigl(H^{*iT}\tau_2\tau_aH\bigr)^\dagger
 \bigl(H^{*iT}\tau_2\tau_aH\bigr) ,
 \label{eq:lagrangian}
\end{align}
with repeated indices summed and $T$ denoting the transpose in isospin space. We keep the physical meson masses in the kinetic terms, $\mathsf M_H=\operatorname{diag}(m_{D^0},m_{D^+})$ and $\mathsf M_{H^*}=\operatorname{diag}(m_{D^{0*}},m_{D^{+*}})$, and measure all energies from $m_{D^0}$, so that the residual masses are
\begin{equation}
 \delta=\operatorname{diag}\left(0,\,m_{D^+}-m_{D^0}\right),
 \qquad
 \delta^*=\operatorname{diag}\left(m_{D^{0*}}-m_{D^0},\,m_{D^{+*}}-m_{D^0}\right).
\end{equation}
We use $m_{D^0}=1864.84$, $m_{D^+}=1869.66$, $m_{D^{+*}}=2010.26$ and $m_{D^{0*}}=2006.85$~MeV~\cite{PDG2024}. The pion field enters through
\begin{equation}
 \pi=
 \begin{pmatrix}
 \pi^0/\sqrt{2} & \pi^+\\
 \pi^- & -\pi^0/\sqrt{2}
 \end{pmatrix},
\end{equation}
where $g$ is the $D^*D\pi$ axial coupling of heavy-hadron chiral perturbation theory (HH$\chi$PT)~\cite{Wise1992,BurdmanDonoghue1992,Yan1992} and $f_\pi=130$~MeV. The photon couples through the magnetic field $\mathbf B=\boldsymbol\nabla\times\mathbf A$, and $\mu_D=\operatorname{diag}(\mu_{D^0},\mu_{D^+})$ contains the $D^{0*}\to D^0\gamma$ and $D^{+*}\to D^+\gamma$ transition moments. With the factor $1/2$ in Eq.~\eqref{eq:lagrangian}, the radiative width of a constituent is $\Gamma(D^{a*}\to D^a\gamma)=\mu_{D^a}^2k^3/12\pi$. The contact terms have no derivatives and act only in the $S$ wave, which together with the $D^*$ spin gives the $J^P=1^+$ assignment of LHCb~\cite{LHCbStudy}. Derivative contact terms, pion exchange and the other NLO interactions of Ref.~\cite{DaiNLO} are left out.

\subsection{Bound-state pole and contact matching}
Since the $T_{cc}^{+}$ has charge $+1$, it couples to the two charge channels $D^0D^{+*}$ and $D^+D^{0*}$, which we label $0$ and $+$. The second threshold lies higher by
\begin{equation}
 \Delta_+=m_{D^+}+m_{D^{0*}}-m_{D^0}-m_{D^{+*}}=1.410~\text{MeV}.
\end{equation}
Writing $\psi=(D^0D^{+*},\,D^+D^{0*})^T$, the contact terms in Eq.~\eqref{eq:lagrangian} become $-\psi^\dagger V\psi$ with
\begin{equation}
 V=
 \begin{pmatrix}
 C_0+C_1 & C_1-C_0\\
 C_1-C_0 & C_0+C_1
 \end{pmatrix}.
 \label{eq:contact-potential}
\end{equation}
For a state this close to threshold the contact interaction cannot be treated perturbatively and has to be summed to all orders~\cite{KaplanSavageWise}. This gives
\begin{equation}
 T(E)=[1-VG(E)]^{-1}V,
 \qquad
 G(E)=\operatorname{diag}\bigl(G_0(E),G_+(E)\bigr),
 \label{eq:coupled-channel-amplitude}
\end{equation}
where $E$ is measured from the $D^0D^{+*}$ threshold. In power-divergence subtraction (PDS) at the scale $\nu$~\cite{KaplanSavageWise}, the two-meson loop functions are
\begin{equation}
 G_i(E)=\frac{\mu_i}{2\pi}\left(\sqrt{2\mu_i(\Delta_i-E)-i\epsilon}-\nu\right),
 \qquad \Delta_0=0,
 \label{eq:loop-function}
\end{equation}
and $\mu_i$ is the reduced mass in channel $i$.

The bound state is the zero of $\det[1-VG(E)]$ below both thresholds. There is one such zero, at $E=-B_0$, and its distance to the two thresholds defines
\begin{equation}
 B_0=m_{D^0}+m_{D^{+*}}-m_T,\qquad B_+=B_0+\Delta_+,
\end{equation}
together with the binding momenta $\gamma_i=\sqrt{2\mu_iB_i}$. The $D^*$ propagators in Eq.~\eqref{eq:loop-function} carry no width, so the pole sits on the real axis. We treat the decays $D^*\to D\pi$ and $D^*\to D\gamma$ to first order in $g/f_\pi$ and $\mu_D$ (Sec.~\ref{sec:decay-kernels}). This is adequate as long as the resulting width is small compared with $B_0$, as it is for the values found in Sec.~\ref{sec:width-results}.

Close to the pole,
\begin{equation}
 T_{ij}(E)
 =
 \frac{g_i g_j}{E+B_0}
 +T_{ij}^{\rm reg}(E),
 \qquad i,j\in\{0,+\},
 \label{eq:pole-factorization}
\end{equation}
where $g_0$ and $g_+$ are the couplings of the $T_{cc}^{+}$ to the two charge channels. With energy-independent contact interactions the residue is fixed by the energy dependence of the loop functions,
\begin{equation}
 1
 =
 -\sum_{i}g_i^2
 \left.
 \frac{dG_i}{dE}
 \right|_{E=-B_0}
 =
 \frac{\mu_0^2g_0^2}{2\pi\gamma_0}
 +
 \frac{\mu_+^2g_+^2}{2\pi\gamma_+}.
 \label{eq:pole-coupling-normalization}
\end{equation}
The two terms on the right are the probabilities of finding the $T_{cc}^{+}$ in each charge channel, and their sum is one because the state is purely molecular in this theory~\cite{GuoReview}. We solve Eq.~\eqref{eq:pole-coupling-normalization} with an angle $\theta$,
\begin{equation}
 g_0=
 \frac{\sqrt{2\pi\gamma_0}}{\mu_0}\cos\theta,
 \qquad
 g_+=
 \frac{\sqrt{2\pi\gamma_+}}{\mu_+}\sin\theta,
 \label{eq:pole-coupling-parametrization}
\end{equation}
and restrict $-90^\circ\leq\theta\leq90^\circ$ with $g_0\geq0$, so that the sign of $\theta$ gives the relative sign of $g_0$ and $g_+$. Because $\gamma_0$ and $\gamma_+$ differ, $\theta$ mixes charge channels rather than isospin channels; we return to the isospin content in Sec.~\ref{sec:xeft-results}. As a reference point, a purely isoscalar interaction ($C_1=0$) requires $g_+=-g_0$, which at $B_0=0.273$~MeV corresponds to $\theta=-32.35^\circ$.

Given the pole position and the ratio $r=g_+/g_0$, the contact couplings follow from requiring that $1-VG$ annihilate $(1,r)^T$ at the pole. With $G_i\equiv G_i(-B_0)=\mu_i(\gamma_i-\nu)/2\pi$ we find
\begin{align}
 r&=\frac{\mu_0}{\mu_+}\sqrt{\frac{\gamma_+}{\gamma_0}}\tan\theta, &
 C_0&=\frac{r-1}{2(rG_+-G_0)}, &
 C_1&=\frac{r+1}{2(rG_++G_0)},\label{eq:matching}
\end{align}
and these values obey the pole condition
\begin{equation}
 1-(C_0+C_1)(G_0+G_+)+4C_0C_1G_0G_+=0.
 \label{eq:pole}
\end{equation}
At fixed mass the contacts are therefore confined to a curve labeled by $\theta$, and letting the mass float turns this curve into a band. Where $rG_++G_0$ passes through zero, $C_1$ becomes large; this produces long tails in its distribution but does not signal a second pole. Because $\mu_0\neq\mu_+$, the $\nu$ dependence in Eq.~\eqref{eq:loop-function} cannot be absorbed by $C_0$ and $C_1$ alone, and we quote both at $\nu=140$~MeV.

Finally, tree-level HH$\chi$PT relates the two magnetic moments to a single light-quark parameter $\beta$~\cite{Amundson1992,Stewart1998},
\begin{equation}
 \mu_{D^0}=\frac{2e}{3}\left(\beta+\frac{1}{m_c}\right),
 \qquad
 \mu_{D^+}=\frac{e}{3}\left(-\beta+\frac{2}{m_c}\right),
 \label{eq:magnetic-matching}
\end{equation}
with $m_c=1270$~MeV and $e=\sqrt{4\pi/137}$, so that $\beta$ is the only free magnetic parameter.

\subsection{Decay spectra and observation window}
\label{sec:decay-kernels}
At LO the $T_{cc}^{+}$ decays when one of its $D^*$ constituents emits a pion or a photon, giving the final states $D^0D^0\pi^+$, $D^+D^0\pi^0$ and $D^+D^0\gamma$~\cite{FHM}. We call the final particles $D_1D_2x$, with $(D_1,D_2)=(D^0,D^0)$ for the $\pi^+$ mode and $(D^+,D^0)$ for the other two, and work with $q_i^2=2m_i(E_i-m_i)$ in the $T_{cc}^{+}$ rest frame. The double-differential rates are
\begin{align}
 \mathcal W_{\pi^+}
 &\equiv
 \frac{d^2\Gamma_{\pi^+}}{dq_1^2\,dq_2^2}
 =
 \frac{g^2p_{\pi^+}^2}{24\pi^2f_\pi^2}
 \gamma_0 c_\theta^2
 \left|
 \frac{1}{q_1^2+\gamma_0^2}
 +
 \frac{1}{q_2^2+\gamma_0^2}
 \right|^2 ,
 \label{eq:charged-pion-kernel}
 \\
 \mathcal W_{\pi^0}
 &\equiv
 \frac{d^2\Gamma_{\pi^0}}{dq_1^2\,dq_2^2}
 =
 \frac{g^2p_{\pi^0}^2}{24\pi^2f_\pi^2}
 \left|
 \frac{\sqrt{\gamma_0}\,c_\theta}
      {q_2^2+\gamma_0^2}
 -
 \frac{\sqrt{\gamma_+}\,s_\theta}
      {q_1^2+\gamma_+^2}
 \right|^2 ,
 \label{eq:neutral-pion-kernel}
 \\
 \mathcal W_\gamma
 &\equiv
 \frac{d^2\Gamma_\gamma}{dq_1^2\,dq_2^2}
 =
 \frac{E_\gamma^2}{24\pi^2}
 \left|
 \frac{\sqrt{\gamma_0}\,c_\theta\mu_{D^+}}
      {q_2^2+\gamma_0^2}
 +
 \frac{\sqrt{\gamma_+}\,s_\theta\mu_{D^0}}
      {q_1^2+\gamma_+^2}
 \right|^2 ,
 \label{eq:radiative-kernel}
\end{align}
where $c_\theta=\cos\theta$ and $s_\theta=\sin\theta$. In the $\pi^0$ and $\gamma$ modes the two terms come from the two charge channels. In each, the propagator of the decaying $D^*$ depends on the momentum of the spectator, and the sign of $\theta$ sets the relative sign of the two terms and hence their interference.

LHCb measures distributions in $m\equiv m_{DD}$. For fixed $m$ the pion or photon carries the energy
\begin{equation}
 E_3(m)=\frac{m_T^2-m^2+m_3^2}{2m_T},
 \label{eq:emitted-particle-energy}
\end{equation}
and for the pion we use $p_\pi^2=2m_\pi(E_\pi-m_\pi)$. Energy conservation gives
\begin{equation}
 q_2^2(q_1^2,m)
 =
 2m_2
 \left[
 m_T-m_1-m_2-E_3(m)-\frac{q_1^2}{2m_1}
 \right],
 \label{eq:second-momentum-variable}
\end{equation}
and hence
\begin{equation}
 \mathcal K_x(m)
 \equiv
 \frac{d\Gamma_x}{dm}
 =
 2m_2\frac{m}{m_T}
 \int dq_1^2\,
 \mathcal W_x
 \bigl(q_1^2,q_2^2(q_1^2,m)\bigr),
 \qquad
 x\in\{\pi^+,\pi^0,\gamma\},
 \label{eq:invariant-mass-kernel}
\end{equation}
where $q_1^2=(m_1/m_T)[(m_T-m_1)^2-s_{23}]$ and $s_{23}$ is integrated between its Dalitz limits at fixed $m$~\cite{PDG2024}. The $D^0D^0$ spectrum is then $\mathcal K_{\pi^+}$, while the $D^+D^0$ spectrum is $\mathcal K_{\pi^0}+\mathcal K_\gamma$, because the data do not distinguish the two final states. A common normalization $N$ converts both into yields (Sec.~\ref{sec:bayes}). Since the $\pi^+$ spectrum scales as $Ng^2\cos^2\theta$, the pion data mostly constrain products of $N$ and the couplings rather than $N$ and $g$ separately. The fitted $D^+D^0$ bins stop near the $\pi^0$ endpoint, while the photon spectrum continues up to $m=m_T$. The full radiative width therefore includes an extrapolation beyond the fitted range, and the bin selection is held fixed when the mass is varied. Finite-range corrections, pion loops, final-state rescattering and the detector response are not included.

\section{Bayesian calibration}\label{sec:bayes}
\subsection{Bayesian comparison with data}
\label{sec:bayesian-comparison}
To determine the parameters of the decay model, we compare its predictions with the measured invariant-mass spectra using Bayesian statistics. This comparison provides a joint probability distribution for the parameters, allowing us to study their uncertainties as well as their correlations. The latter are particularly important when different combinations of couplings and normalization give similar predictions.

The starting point is Bayes' theorem,
\begin{equation}
p(\boldsymbol\alpha\mid D)=\frac{p(D\mid\boldsymbol\alpha)p(\boldsymbol\alpha)}{p(D)},
\qquad p(D)=\int p(D\mid\boldsymbol\alpha)p(\boldsymbol\alpha)\,d\boldsymbol\alpha,
\end{equation}
where $\boldsymbol\alpha$ denotes the model parameters and $D$ the data. The prior $p(\boldsymbol\alpha)$ describes our assumptions before the comparison with the spectra, while the likelihood $p(D\mid\boldsymbol\alpha)$ specifies the distribution of data predicted by a given parameter choice. Their product determines the posterior $p(\boldsymbol\alpha\mid D)$. The evidence $p(D)$ normalizes this distribution. It is independent of the parameters within a given calibration and is not evaluated for model comparison here.

For the fixed-mass calculation we sample $\boldsymbol\alpha=(\theta,N,\beta,g,\sigma,\tau)$. The angle $\theta$ determines the signed charge-channel residues introduced in Section~\ref{sec:theory}, $g$ is the dimensionless axial coupling, and $\beta$ is the magnetic coupling, with units of inverse energy. The normalization $N$ converts the calculated distributions into the numerical yield convention of the data. The remaining two parameters describe the covariance: $\sigma$ is a dimensionless fractional normalization-discrepancy amplitude and $\tau$ is a correlation length in invariant mass, measured in MeV. For the free-mass calculation we additionally sample $B_0=m_{D^0}+m_{D^{+*}}-m_T$, keeping the constituent masses fixed.

The two observed spectra are labeled by $c=1$ for $D^0D^0$ and $c=2$ for $D^+D^0$. For each spectrum we collect the $n_c$ measured values in a vector $\mathbf y_c$. The prediction in bin $j$ is obtained by averaging over its lower and upper boundaries, $\ell_{cj}$ and $u_{cj}$,
\begin{equation}
p_{cj}(\boldsymbol\alpha)=\frac{N}{u_{cj}-\ell_{cj}}
\int_{\ell_{cj}}^{u_{cj}}\frac{d\Gamma_c}{dm_{DD}}(\boldsymbol\alpha)\,dm_{DD}.
\end{equation}
Here $m_{DD}$ is the invariant mass of the charm-meson pair. The rate $\Gamma_1$ contains the $D^0D^0\pi^+$ final state, whereas $\Gamma_2$ contains the sum of $D^+D^0\pi^0$ and $D^+D^0\gamma$. The kernels are set to zero outside their physical support. This averaging is needed because the distributions vary rapidly near threshold. The factor $N$ includes the rate-to-yield and bin-width convention; it is not a separately known absolute exposure.

We describe the agreement between a prediction and the data using a multivariate Gaussian likelihood,
\begin{equation}
p(D_c\mid\boldsymbol\alpha)=
\frac{\exp[-\tfrac12\boldsymbol\Delta_c^T\Sigma_c^{-1}\boldsymbol\Delta_c]}
{(2\pi)^{n_c/2}\sqrt{\det\Sigma_c}},
\qquad \boldsymbol\Delta_c=\mathbf y_c-\mathbf p_c(\boldsymbol\alpha),
\end{equation}
where $\mathbf p_c$ is the prediction vector, $\boldsymbol\Delta_c$ the residual vector, and $\Sigma_c$ the covariance matrix; $T$ denotes a transpose. This is a likelihood for the supplied background-subtracted yields rather than raw event counts. Since the covariance depends on the parameters, its determinant must be included in the likelihood. Otherwise, increasing the uncertainty could improve the apparent agreement without the corresponding normalization penalty.

Suppressing the channel index, the covariance is given by
\begin{equation}
\Sigma_{ij}=s_i^2\delta_{ij}
+10^{-4}s_i s_j\exp\!\left[-\frac{(m_i-m_j)^2}{2\tau^2}\right]
+\sigma^2p_i p_j.
\end{equation}
Here $i,j$ label bins, $s_i$ is the experimental statistical uncertainties, $m_i$ the bin-center invariant mass, and $\delta_{ij}$ the Kronecker delta. The first term assumes uncorrelated statistical errors. The second introduces a Gaussian correlation in invariant mass, with an uncertainty amplitude of one percent of the statistical errors in each bin. The last term describes a correlated normalization fluctuation of fractional size $\sigma$. It is proportional to $p_i p_j$ and thus changes the normalization coherently within a channel. 

The parameter $\tau$ controls the correlation length of the additional Gaussian covariance contribution between invariant-mass bins. The dimensionless parameter $\sigma$ describes a fractional model-discrepancy amplitude, taken to be fully correlated within each spectrum. This prescription accounts for uncertainty in the predicted normalization, but does not represent arbitrary spectral-shape corrections  or a complete EFT truncation-error estimate. Both parameters are marginalized over in the calibration.

The two spectra are taken to be conditionally independent,
\begin{equation}
p(D\mid\boldsymbol\alpha)=p(D_1\mid\boldsymbol\alpha)p(D_2\mid\boldsymbol\alpha),
\end{equation}
and the common values of $\sigma$ and $\tau$ do not introduce an explicit cross-channel covariance block. The common normalization additionally assumes a suitable relative-efficiency treatment for the two channels.

The next ingredient is the prior distribution. We take the sampled parameters to be independent before conditioning on the spectra, with
\begin{align}
\theta&\sim\mathcal U(-90^\circ,90^\circ),&N&\sim\mathcal U(0,20),\nonumber\\
g&\sim\mathcal U(0,1),&\beta&\sim\mathcal N(3,1)\ \mathrm{GeV}^{-1},\nonumber\\
\sigma&\sim\operatorname{Gamma}(3,0.05),&\tau&\sim\mathcal U(0.1,5)\ \mathrm{MeV}.
\end{align}
The uniform distribution $\mathcal U(a,b)$ has support between $a$ and $b$. For $\mathcal N$, the arguments denote the mean and standard deviation, and the Gamma distribution uses shape and scale. These choices specify part of the calibration model and need to be considered when interpreting its results.

For the angle we choose symmetric support after fixing the overall residue phase by $\cos\theta\geq0$. Both relative signs are thereby allowed, with equal prior probability. A preference for negative angles can consequently be compared with a prior probability of one half. Uniformity in $\theta$ does not imply a uniform distribution for the charge-channel probabilities or isospin weights. The normalization is restricted to positive values. For $g$ we use a positive order-one range. The spectra depend on $g^2$, so restricting its sign fixes a convention. These uniform priors should not be understood as being uninformative under all parametrizations: the pion distributions largely constrain $Ng^2$, and the bounds can therefore influence the separate extraction of $N$ and $g$. In addition, changing the yield units requires a corresponding change of the numerical prior for $N$. For $\beta$ we use a scale of a few GeV$^{-1}$, with a standard deviation of $1$ GeV$^{-1}$, informed by \cite{FHM}. To study its influence, we repeat the fixed-mass calibration with the broader choice $\beta\sim\mathcal N(3,3)$ GeV$^{-1}$.

The Gamma prior keeps $\sigma$ nonnegative and favors a modest normalization uncertainty. Its mean is $0.15$ and its standard deviation is approximately $0.087$. These values are modeling assumptions; they are not obtained from an order-by-order EFT error estimate. For $\tau$ we cover lengths below the $0.5$-MeV bin width up to roughly the selected mass window. The lower endpoint avoids the undefined expression at $\tau=0$, while the upper endpoint gives a finite sampling range, testing momentum correlations. 

The fixed reference mass is $m_T=3874.827$ MeV, giving $B_0=0.273$ MeV and $B_+=1.683$ MeV. For the second calibration we use
\begin{equation}
B_0\sim\mathcal U(0.02,2)\ \mathrm{MeV},\qquad
m_T=m_{D^0}+m_{D^{+*}}-B_0.
\end{equation}
Positive binding preserves the domain of the real binding momenta. The chosen interval avoids the exact threshold and covers a broad shallow-binding region for a sensitivity study. No external mass likelihood is included. The resulting mass distribution thus describes what the spectra imply within the LO decay and observation models.

The final step is the numerical sampling of the joint posterior. We use the No-U-Turn sampler~\cite{NUTS} implemented in Turing~\cite{Turing}, with four chains and 2000 warmup and 2000 retained iterations per chain. Warmup adapts the sampler and is discarded. The target acceptance probability is $0.95$ and the maximum tree depth, which bounds the trajectory expansion, is 12. Convergence is examined using between-chain diagnostics, effective sample sizes and checks for divergences.

The physical-parameter distributions are obtained by marginalizing over $\sigma$ and $\tau$, rather than fixing these nuisance quantities at a best-fit point. Derived quantities are calculated for each joint draw, retaining the correlations. We report medians and central 68\% credible intervals, bounded by the 16th and 84th percentiles.

At fixed mass the amplitude dependence is factored exactly. For the free-mass fit we use shape-preserving interpolation of tabulated kernels. Comparison with direct calculations at posterior points gives maximum errors of $4.55\times10^{-6}$ in units of the statistical error and $8.19\times10^{-6}$ in log likelihood. Exact kernels are used for the subsequent spectra and width calculations.

\subsection{Experimental data selection}\label{sec:data}

We use the background subtracted, invariant-mass spectra corresponding to Fig.~4 of Ref.~\cite{LHCbStudy}, with the supplied statistical errors. The two selected spectra contain 22 data points in total. At the fixed reference mass $m_{T,\rm ref}=3874.827$ MeV, the selection for the range of the invariant mass spectrum is
\begin{center}
\begin{tabular}{lll}\toprule
Observed spectrum & Lower boundary & Upper boundary\\\midrule
$D^0D^0$ & $2m_{D^0}$ & $m_{T,\rm ref}-m_{\pi^+}$\\
$D^+D^0$ & $m_{D^+}+m_{D^0}$ & $m_{T,\rm ref}-m_{\pi^0}$\\\bottomrule
\end{tabular}
\end{center}
Both the neutral-pion and photon contributions enter the second spectrum. The latter's physical endpoint is $m_T$, higher than the selected upper boundary, however these points are excluded in the current work.

\subsection{Closure tests and numerical validation}

To examine parameter recovery in our calibration setup, we perform
two closure tests using mock experimental data generated at known
parameter values. In both cases, we retain the experimental
statistical uncertainties in the likelihood. The first test uses
the generated mean spectrum without added noise, while the second
uses one realization with Gaussian noise drawn from the full
covariance model at the injected parameter values.

The extracted parameter values and the corresponding injected
values are shown in Table~\ref{tab:closure1} for the fixed-mass case.
For both tests, all injected values lie within their respective
marginal central 68\% credible intervals. The maximum $\widehat R$
values are 1.00110 and 1.00177, and the minimum bulk effective sample
sizes are 3252 and 2444 for the noiseless and noisy tests,
respectively. These diagnostics support adequate numerical exploration of the monitored posterior distributions.

The broad intervals for some parameters reflect degeneracies and
limited sensitivity of the considered observables. These two examples demonstrate
parameter recovery and numerical consistency for the selected
synthetic data sets. With these checks in place, we proceed to calibrate the model against the experimental spectra.

\begin{table}[htbp]
\centering
\small
\begin{tabular}{llll}
\toprule
Parameter & Injected & Without added noise & With noise \\
\midrule
$\theta$ (degrees)
& $15$
& $14.90^{+17.00}_{-17.03}$
& $7.60^{+17.00}_{-16.29}$ \\

$N$
& $8$
& $5.56^{+7.44}_{-3.44}$
& $4.48^{+6.92}_{-2.88}$ \\

$\beta$ (GeV$^{-1}$)
& $3$
& $2.70^{+0.91}_{-0.92}$
& $2.58^{+0.89}_{-0.90}$ \\

$g$
& $0.333$
& $0.422^{+0.289}_{-0.158}$
& $0.433^{+0.299}_{-0.169}$ \\

$\sigma$
& $0.13$
& $0.130^{+0.092}_{-0.0631}$
& $0.127^{+0.090}_{-0.061}$ \\

$\tau$ (MeV)
& $2.55$
& $2.54^{+1.65}_{-1.66}$
& $2.510^{+1.670}_{-1.632}$ \\
\bottomrule
\end{tabular}
\caption{Results of closure tests with and without added noise to the mock experimental data. In both cases all parameter values lie comfortably within the 68\% credible intervals.}
\label{tab:closure1}
\end{table}

\section{Results}
\label{sec:results}

We first examine the posterior distributions and the parameter combinations constrained by the spectra. We then compare the descriptions of the data obtained with fixed and variable mass, before discussing prior sensitivity, the matching to the XEFT couplings, and the predicted partial widths.

Unless stated otherwise, we report posterior medians with
asymmetric uncertainties, derived from the 68\% credible intervals of the posteriors. Derived quantities are evaluated for each joint posterior draw before their distributions are summarized.

\subsection{Posterior parameter distributions}
\label{sec:posterior-results}

\begin{figure}[H]
\centering
\includegraphics[
  width=\linewidth,
  height=0.78\textheight,
  keepaspectratio
]{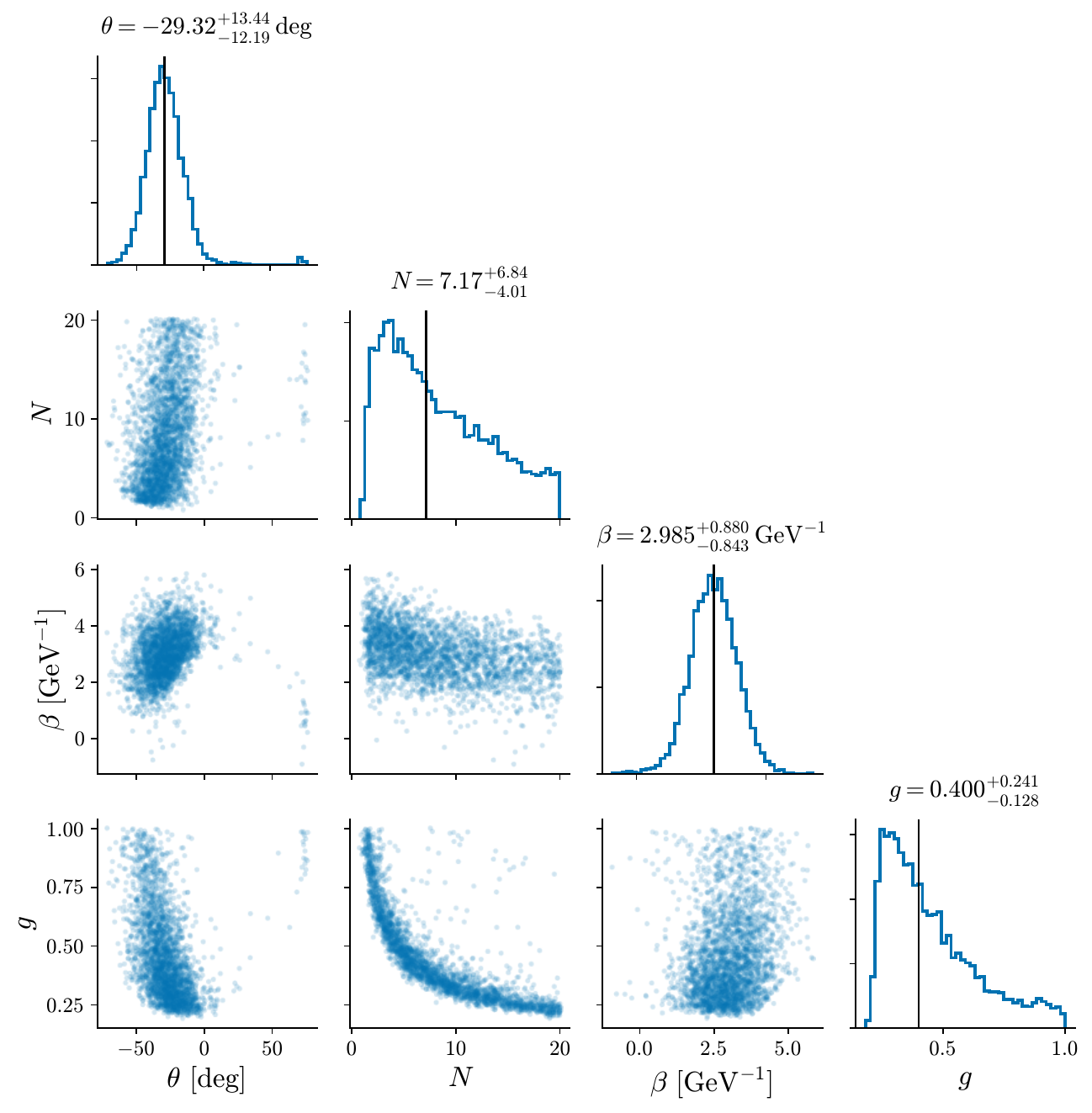}
\caption{
Joint posterior distributions of the mixing angle $\theta$,
yield normalization $N$, axial coupling $g$, and magnetic
coupling $\beta$ in the fixed-mass calibration.
The covariance parameters $\sigma$ and $\tau$ are marginalized.
The distributions exhibit a pronounced dependence between
$N$ and $g$, together with a smaller positive-angle branch.
The free-mass results are compared with this calibration in
Figs.~\ref{fig:mass} and~\ref{fig:prior}.
}
\label{fig:corner}
\end{figure}

Figure~\ref{fig:corner} shows the joint posterior distributions of the mixing angle $\theta$, the yield normalization $N$, the axial coupling $g$, and the magnetic coupling $\beta$ for the fixed-mass calibration. The covariance parameters $\sigma$ and $\tau$ are marginalized in this figure. The corresponding numerical results for both mass treatments are collected in Table~\ref{tab:parameters}.

\begin{table}[htbp]
\centering
\small
\begin{tabular}{lll}
\toprule
Quantity & Fixed mass & Free mass \\
\midrule
$B_0$ (MeV)
& $0.273$ (fixed)
& $0.541^{+0.184}_{-0.127}$ \\

$m_T$ (MeV)
& $3874.827$ (fixed)
& $3874.559^{+0.127}_{-0.184}$ \\

$\theta$ (degrees)
& $-29.32^{+13.44}_{-12.19}$
& $-27.97^{+11.87}_{-10.84}$ \\

$N$
& $7.17^{+6.84}_{-4.01}$
& $6.85^{+7.09}_{-3.66}$ \\

$g$
& $0.400^{+0.241}_{-0.127}$
& $0.495^{+0.265}_{-0.161}$ \\

$\beta$ (GeV$^{-1}$)
& $2.985^{+0.880}_{-0.843}$
& $2.870^{+0.932}_{-0.867}$ \\

$\sigma$
& $0.132^{+0.094}_{-0.063}$
& $0.129^{+0.093}_{-0.063}$ \\

$\tau$ (MeV)
& $2.563^{+1.667}_{-1.702}$
& $2.544^{+1.663}_{-1.659}$ \\

$Ng^2$
& $1.094^{+0.320}_{-0.186}$
& $1.619^{+0.556}_{-0.365}$ \\

$Ng^2\cos^2\theta$
& $0.808^{+0.123}_{-0.108}$
& $1.203^{+0.382}_{-0.247}$ \\

$P(\theta<0\mid D)$
& $0.9760$
& $0.9819$ \\
\bottomrule
\end{tabular}
\caption{
Calibrated parameters and derived normalization combinations
for the fixed-mass and free-mass analyses.
Values denote posterior medians with marginal central 68\%
credible intervals expressed as asymmetric uncertainties.
The normalization $N$ and the combinations containing it
retain the supplied yield convention.}
\label{tab:parameters}
\end{table}

Both calibrations favor a negative mixing angle. With the symmetric angle prior, the prior probabilities of positive and negative angles are equal, while the posterior probability of a negative angle is approximately 98\% in both mass treatments. In our convention, a negative angle corresponds to opposite signs of the couplings $g_0$ and $g_+$. The relation between this statement and the molecular isospin content is discussed in Sec.~\ref{sec:xeft-results}.

The dependence between $N$ and $g$ follows from the structure
of the decay amplitudes.
The pion contributions to the yields are proportional to
$Ng^2$ multiplied by angle-dependent kernels.
Increasing $g$ can therefore be compensated by decreasing $N$,
leaving similar predicted spectra.
As shown in Table~\ref{tab:parameters}, the combinations
$Ng^2$ and $Ng^2\cos^2\theta$ are more tightly constrained
than $N$ and $g$ separately.
The radiative contribution introduces additional dependence
on $\beta$ and the fixed charm-quark magnetic term,
which partly breaks this normalization degeneracy.
The resulting correlations between $g$ and $\beta$
reflect the information carried by the combined spectra;
they do not imply an operator relation between the axial
and magnetic interactions.

The numerical sampling diagnostics support the central posterior summaries. For the fixed-mass calibration, the maximum $\widehat R$ is 1.00255, the minimum bulk effective sample size is 1591, and the minimum tail effective sample size is 781. The corresponding values for the free-mass calibration are 1.00147, 2940, and 2076. The convergence diagnostics and effective sample sizes
support adequate sampling of the main posterior distributions in both calibrations. The small positive-angle branch is estimated with lower relative precision, so we report the negative-angle preference as  approximately 98\% rather than assigning excessive precision to its posterior probability.

\subsection{Description of the spectra and mass sensitivity}
\label{sec:spectra-mass-results}

\begin{figure}[htbp]
\centering
\includegraphics[width=\linewidth]{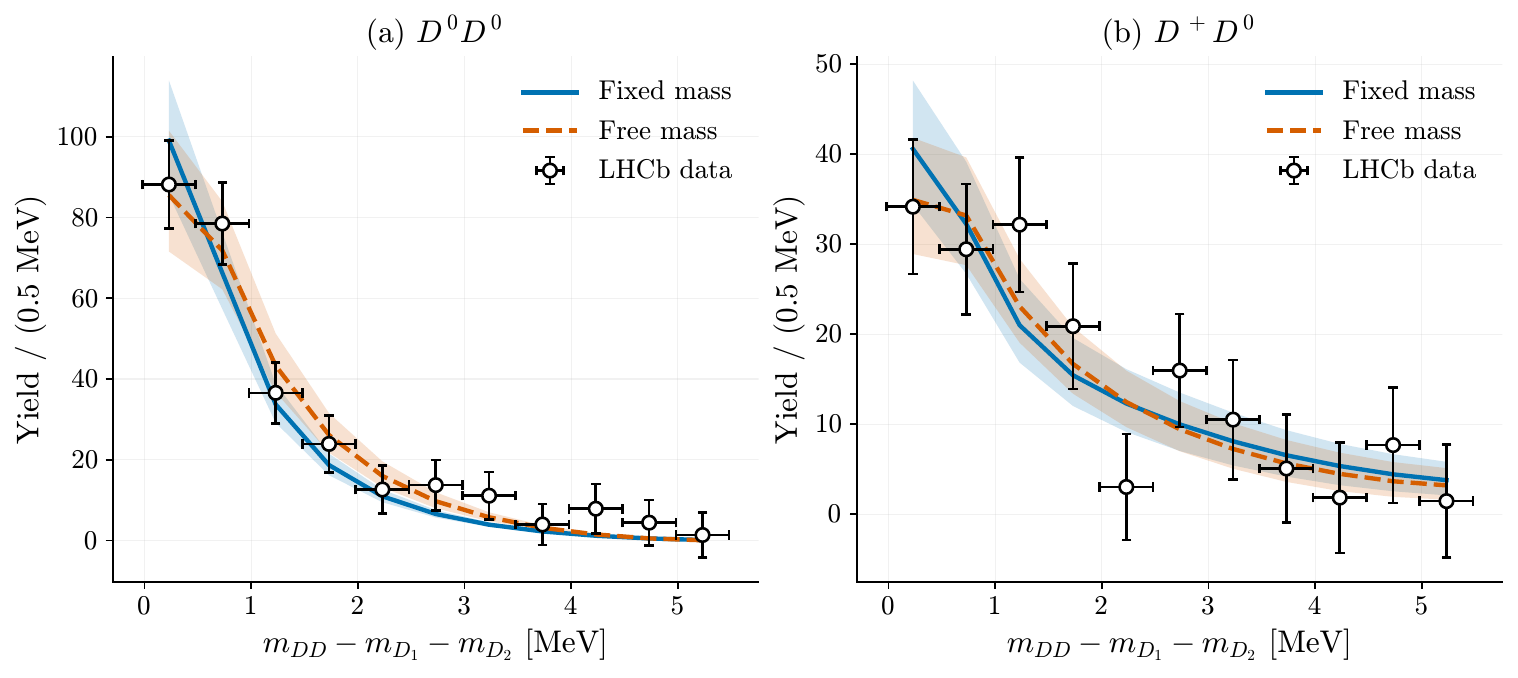}
\caption{
Bin-averaged spectra for the fixed-mass and free-mass
calibrations, compared with the experimental. Curves and shaded regions show the posterior median
spectrum and its central 68\% parameter-uncertainty band.}
\label{fig:spectra}
\end{figure}

A comparison between the calibrated spectra and the data is shown in Fig.~\ref{fig:spectra} for both mass cases.

\begin{figure}[htbp]
\centering
\includegraphics[width=\linewidth]{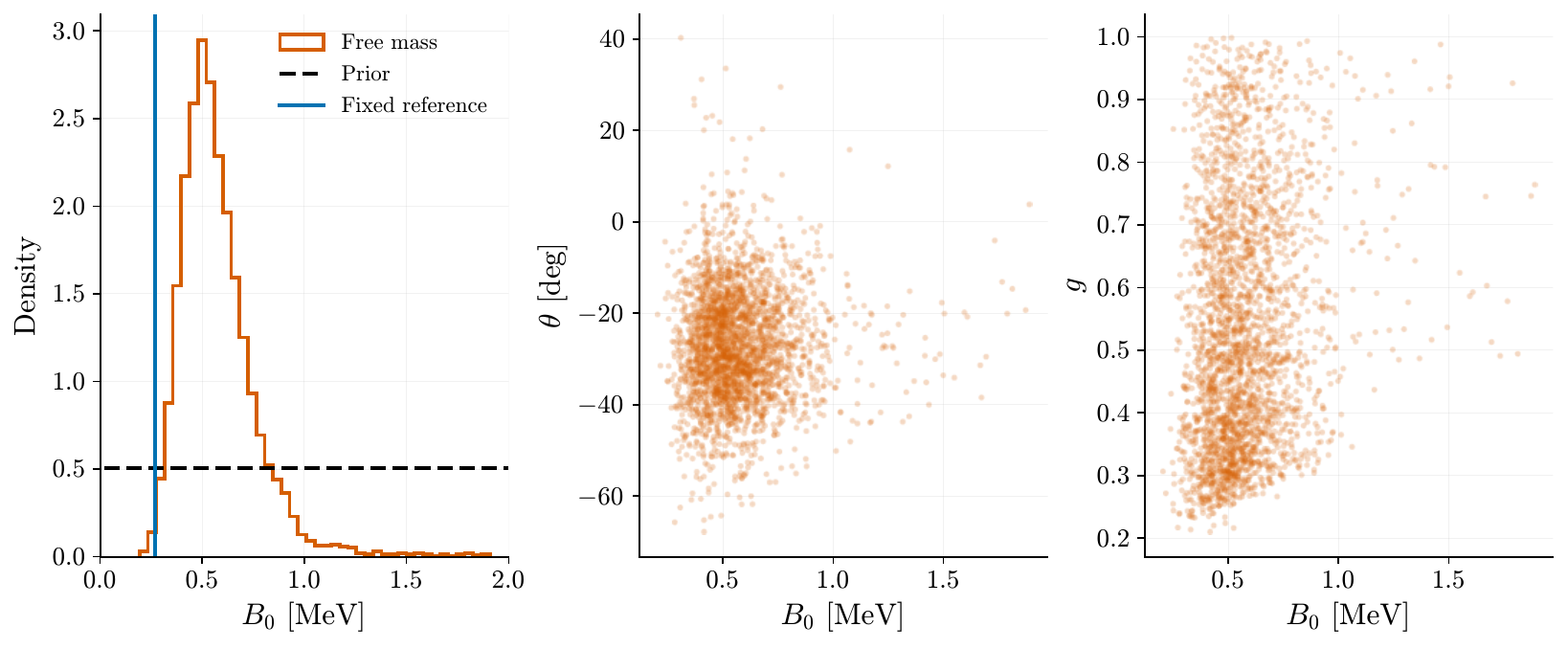}
\caption{
Binding-energy prior and posterior in the free-mass
calibration, together with the joint posterior dependence
on the mixing angle and axial coupling. The fixed reference value $B_0=0.273$ MeV lies below
the central 95\% free-mass credible interval. The inferred binding remains conditional on the
leading-order dynamics and observation model.}
\label{fig:mass}
\end{figure}

Allowing the mass to vary gives
\begin{equation}
 B_0=0.541^{+0.184}_{-0.127}\ \mathrm{MeV},
 \qquad
 m_T=3874.559^{+0.127}_{-0.184}\ \mathrm{MeV},
\end{equation}
for the binding energy and mass, respectively. This value is not compatible with the experimentally found binding energy of $0.273 \ \mathrm{MeV}$, which even lies outside the central 95\% credible interval, given by $[0.315,1.013]$ MeV. Furthermore, we find 
\begin{equation}
 P(B_0<0.273\ \mathrm{MeV}\mid D)=0.0055
\end{equation}
within the free-mass model, indicating some tension between the two approaches. The binding-energy posterior and its dependence on $\theta$ and $g$ are shown in Fig.~\ref{fig:mass}.

The mixing-angle median changes by only $1.35^\circ$ between the two calibrations.
In contrast, the median axial coupling increases by approximately 24\%, while the median of $Ng^2$ increases by approximately 48\%. Changing the binding modifies the available phase space and the molecular decay kernels, so the normalization required to describe the observed yields changes as well. The larger change in the axial coupling can also be seen in the larger Pearson correlation between the binding energy and the axial coupling compared to the Pearson correlation between the mixing-angle and binding energy
\begin{equation}
 \operatorname{corr}(B_0,\theta)=0.038,
 \qquad
 \operatorname{corr}(B_0,g)=0.207.
\end{equation}

To assess agreement with the data, we evaluate the
quadratic residual
\begin{equation}
 Q(\boldsymbol{\alpha})
 =
 \sum_{c=1}^{2}
 \boldsymbol{\Delta}_c^{T}
 \Sigma_c^{-1}
 \boldsymbol{\Delta}_c,
 \qquad
 \boldsymbol{\Delta}_c
 =
 \boldsymbol{y}_c-
 \boldsymbol{p}_c(\boldsymbol{\alpha}),
 \label{eq:quadratic-residual-results}
\end{equation}
for each posterior draw. Here $\boldsymbol{\alpha}$ denotes the full parameter
vector, $\boldsymbol{y}_c$ is the observed yield vector in channel $c$, $\boldsymbol{p}_c$ is its predicted mean, and $\Sigma_c$ is the corresponding covariance matrix. We obtain $Q=17.79^{+2.68}_{-1.38}$ for fixed mass and $Q=14.11^{+3.22}_{-1.86}$ for free mass. Posterior predictive checks based on this discrepancy indicate that both calibrations provide reasonable descriptions of the spectra within the assumed covariance. The smaller residual in the free-mass calibration alone does not establish a model preference. A dedicated predictive or Bayesian model comparison would be required for this conclusion. More precise experimental data, together with improved control of the observation model, could strengthen this assessment.

The binding-energy extraction also remains conditional on the leading-order dynamics. The NLO calculation of Ref.~\cite{DaiNLO} includes pion-exchange loops,
final-state rescattering, and additional contact interactions that modify the decay distributions. Their effect on the inferred binding energy and the comparison of the two mass treatments will be investigated in future work.

\subsection{Prior dependence and parameter identifiability}
\label{sec:prior-results}

\begin{figure}[htbp]
\centering
\includegraphics[width=\linewidth]{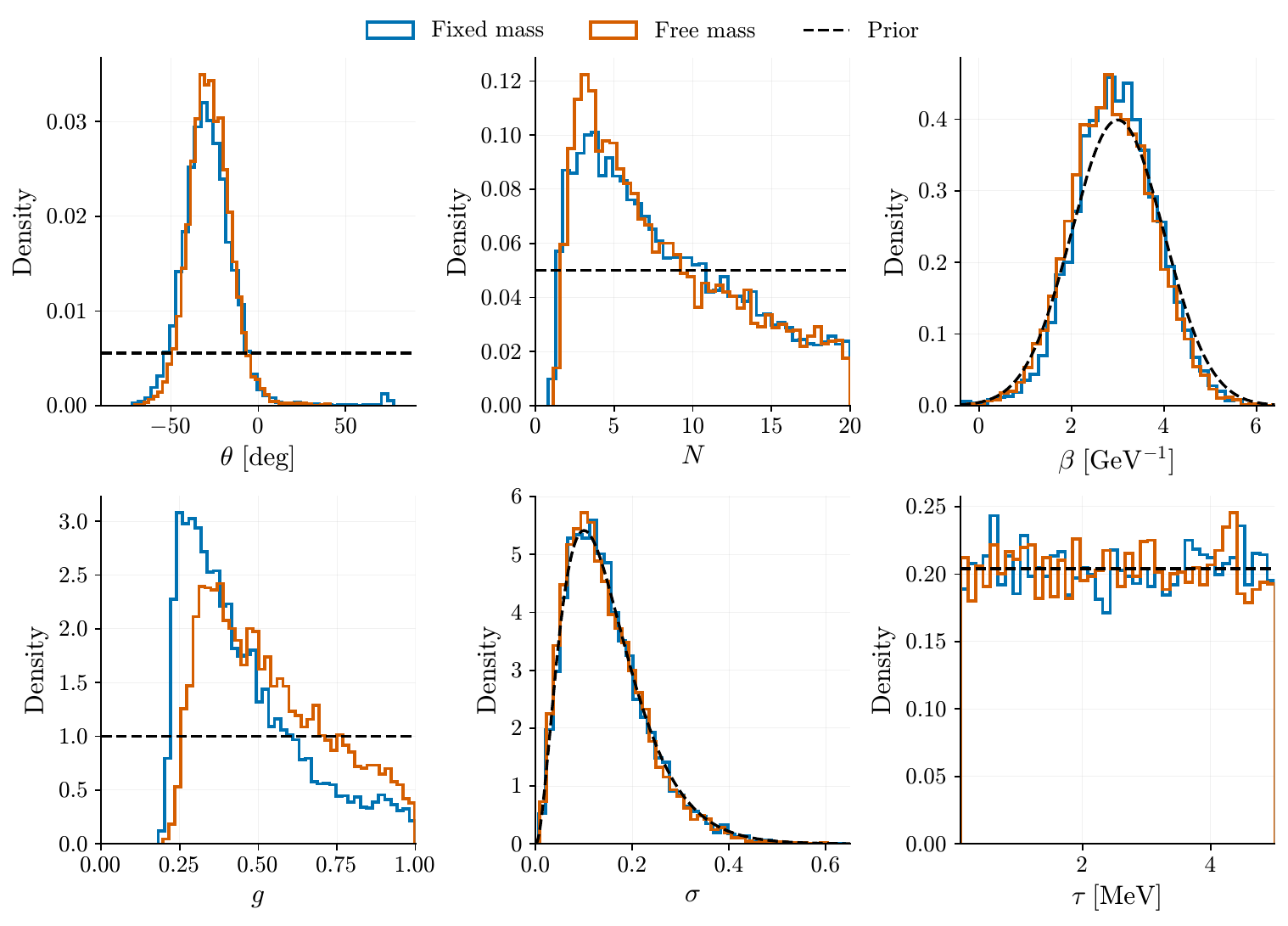}
\caption{Marginal prior and posterior distributions for the fixed-mass and free-mass calibrations. The limited updating of $\beta$, $\sigma$, and $\tau$ indicates that these quantities remain weakly constrained by the spectra. The mixing-angle distributions are similar in the two mass treatments, while allowing the mass to vary shifts the axial-coupling distribution toward larger values.}
\label{fig:prior}
\end{figure}

The posterior distributions must also be interpreted in relation to their priors. Figure~\ref{fig:prior} compares the marginal prior and posterior distributions for both calibrations. The spectra constrain the combination $Ng^2$ more strongly than $N$ and $g$ separately, since an increase in the axial coupling can be compensated by a decrease in the yield normalization. Their separate extraction therefore remains influenced by the adopted priors.

The present spectra provide limited additional information on $\beta$, $\sigma$, and $\tau$. Complementary measurements, such as independent radiative-decay data constraining $\beta$, could improve the coupling extraction. Improved precision and additional information on the residual structure could also help constrain the covariance parameters, although the sensitivity to $\tau$ is limited by the small amplitude assigned to the momentum-dependent covariance. The weak updating of these parameters does not independently validate their prior choices.

To examine the influence of the magnetic prior, we repeat the fixed-mass calibration with its standard deviation increased from $1$ to $3$~GeV$^{-1}$, keeping its mean at $3$~GeV$^{-1}$ and all other priors unchanged. The results are summarized in Table~\ref{tab:sensitivity}. The posterior median and central 68\% credible interval of $\theta$ remain similar, indicating that the mixing-angle conclusion is stable under this variation. In contrast, the mean in $\beta$ remains similar, while the posterior uncertainty increases substantially, and its central 68\% credible interval includes negative values. The extraction of $\beta$ therefore remains sensitive to its prior, while the central mixing-angle result is largely unchanged under this particular test.

\begin{table}[htbp]
\centering
\small
\begin{tabular}{llll}
\toprule
Configuration & $\theta$ (degrees) & $g$ & $\beta$ (GeV$^{-1}$) \\
\midrule
Default $\beta$ prior & $-29.32^{+13.44}_{-12.19}$ & $0.400^{+0.241}_{-0.127}$ & $2.98^{+0.88}_{-0.84}$ \\
Broad $\beta$ prior & $-29.35^{+15.05}_{-13.53}$ & $0.422^{+0.273}_{-0.142}$ & $2.67^{+1.96}_{-3.27}$ \\
\bottomrule
\end{tabular}
\caption{Fixed-mass magnetic-prior sensitivity check using bin-averaged predictions. The Gaussian prior for $\beta$ has mean $3$~GeV$^{-1}$ and standard deviation $1$~GeV$^{-1}$ in the default calculation and $3$~GeV$^{-1}$ in the broad-prior calculation. Both calculations use the symmetric angle prior, and all other priors remain unchanged.}
\label{tab:sensitivity}
\end{table}

\subsection{XEFT couplings and isospin interpretation}
\label{sec:xeft-results}

Using the matching relations introduced above, we translate the joint posterior draws into the XEFT couplings listed in Table~\ref{tab:derived-xeft}. Both mass treatments favor opposite signs for the couplings $g_0$ and $g_+$ (which relates to $C_0$ and $C_1$ via Eq.~\ref{eq:matching}), enhancing their isoscalar combination (i.e. $I=0$). Allowing the mass to vary changes the coupling strengths but leaves this physical picture largely unchanged. The magnetic coefficients also remain similar between the two calibrations, although their uncertainties retain the prior dependence discussed above.

\begin{table}[htbp]
\centering
\small
\begin{tabular}{lll}
\toprule
Quantity & Fixed mass & Free mass \\
\midrule
$r=g_+/g_0$ & $-0.887^{+0.438}_{-0.510}$ & $-0.729^{+0.332}_{-0.380}$ \\
$g_0$ & $0.01077^{+0.00110}_{-0.00154}$ & $0.01297^{+0.00153}_{-0.00170}$ \\
$g_+$ & $-0.00958^{+0.00423}_{-0.00338}$ & $-0.00954^{+0.00387}_{-0.00324}$ \\
$\mu_{D^0}$ & $0.762^{+0.177}_{-0.171}$ & $0.738^{+0.189}_{-0.175}$ \\
$\mu_{D^+}$ & $-0.142^{+0.085}_{-0.089}$ & $-0.131^{+0.088}_{-0.094}$ \\
$C_0$ & $-32.15^{+1.61}_{-1.28}$ & $-34.16^{+1.73}_{-1.71}$ \\
$C_1$ & $-16.42^{+32.28}_{-19.68}$ & $-19.63^{+21.40}_{-7.99}$ \\
$X_0=\cos^2\theta$ & $0.756^{+0.162}_{-0.201}$ & $0.780^{+0.141}_{-0.173}$ \\
\midrule
$C_1$: central 95\% & $[-237,229]$ & $[-138,119]$ \\
\bottomrule
\end{tabular}
\caption{Derived XEFT quantities evaluated from the joint posterior draws. $g_0$ and $g_+$ couplings have units MeV$^{-1/2}$, magnetic coefficients GeV$^{-1}$, and contact coefficients GeV$^{-2}$. Contact terms use the power-divergence-subtraction scheme at $\nu=140$ MeV. Values denote posterior medians with marginal central 68\% credible intervals. The final row displays the broader central 95\% intervals for $C_1$.}
\label{tab:derived-xeft}
\end{table}

To interpret their magnitude, we define dimensionless contact coefficients,
\begin{equation}
\widehat C_I(\nu)=\frac{\mu_{\rm ref}\nu}{\pi}C_I,
\qquad
I=0,1,
\qquad
\mu_{\rm ref}=967.4107\ \mathrm{MeV},
\label{eq:dimensionless-contacts-results}
\end{equation}
where the normalization accounts for the potential eigenvalues $2C_I$. At $\nu=140$ MeV, one unit corresponds to $23.20$ GeV$^{-2}$. Table~\ref{tab:dimensionless} consequently gives order-one central values, despite the apparently large numbers in GeV$^{-2}$.

\begin{table}[htbp]
\centering
\small
\begin{tabular}{lll}
\toprule
Quantity & Fixed mass & Free mass \\
\midrule
$\widehat C_0$ & $-1.386^{+0.069}_{-0.055}$ & $-1.472^{+0.074}_{-0.075}$ \\
$\widehat C_1$ & $-0.708^{+1.392}_{-0.848}$ & $-0.846^{+0.922}_{-0.345}$ \\
\midrule
$\widehat C_1$: central 95\% & $[-10.20,9.87]$ & $[-5.97,5.13]$ \\
\bottomrule
\end{tabular}
\caption{Dimensionless contact coefficients at $\nu=140$ MeV, defined in Eq.~\eqref{eq:dimensionless-contacts-results}. Values denote posterior medians with marginal central 68\% credible intervals. The final row illustrates the long isovector tails through central 95\% intervals.}
\label{tab:dimensionless}
\end{table}

\subsection{Partial widths and the radiative observation window}
\label{sec:width-results}

The calibrated couplings predict the partial widths listed in Table~\ref{tab:widths}, with the yield normalization $N$ excluded. We denote the widths into $D^0D^0\pi^+$, $D^+D^0\pi^0$, and $D^+D^0\gamma$ by $\Gamma_{\pi^+}$, $\Gamma_{\pi^0}$, and $\Gamma_\gamma$, respectively, and define $\Gamma_{\rm total}=\Gamma_{\pi^+}+\Gamma_{\pi^0}+\Gamma_\gamma$.

\begin{table}[htbp]
\centering
\small
\begin{tabular}{lll}
\toprule
Quantity & Fixed mass & Free mass \\
\midrule
$\Gamma_{\pi^+}$ (keV) & $17.01^{+21.24}_{-8.08}$ & $19.26^{+21.51}_{-9.57}$ \\
$\Gamma_{\pi^0}$ (keV) & $7.45^{+11.35}_{-4.02}$ & $8.22^{+10.76}_{-4.53}$ \\
$\Gamma_\gamma$ (keV) & $7.24^{+7.00}_{-3.57}$ & $6.29^{+6.24}_{-3.30}$ \\
$\Gamma_{\rm total}$ (keV) & $32.51^{+38.19}_{-15.56}$ & $34.81^{+36.93}_{-17.26}$ \\
$\Gamma_\gamma/\Gamma_{\rm total}$ & $0.228^{+0.085}_{-0.088}$ & $0.192^{+0.088}_{-0.090}$ \\
$\Gamma_\gamma$ in fitted bins (keV) & $3.71^{+3.48}_{-1.78}$ & $2.98^{+2.95}_{-1.56}$ \\
Fitted fraction of $\Gamma_\gamma$ & $0.498^{+0.057}_{-0.023}$ & $0.468^{+0.040}_{-0.024}$ \\
$\Gamma_{\pi^0}/\Gamma_{\pi^+}$ & $0.432^{+0.131}_{-0.096}$ & $0.417^{+0.118}_{-0.090}$ \\
$\Gamma_\gamma/(\Gamma_{\pi^+}+\Gamma_{\pi^0})$ & $0.296^{+0.159}_{-0.133}$ & $0.238^{+0.151}_{-0.124}$ \\
\bottomrule
\end{tabular}
\caption{Leading-order partial widths and ratios calculated from the joint posterior draws. Values denote posterior medians with marginal central 68\% credible intervals. The in-window radiative contribution is integrated over the fitted bins, while the full radiative width covers its complete physical support. Component medians need not sum to the median total.}
\label{tab:widths}
\end{table}

Both mass treatments predict pion-dominated decays with a substantial radiative contribution. The median total widths are approximately $32.5$ and $34.8$ keV for fixed and free mass, respectively, with overlapping credible intervals. The corresponding median radiative fractions are approximately 23\% and 19\%. The broad width intervals reflect the remaining coupling uncertainties and their dependence on the yield normalization.

Only about half of the predicted radiative width lies inside the fitted observation window. The selected $D^+D^0$ bins end near the pion endpoint, whereas the photon channel extends to $m_{DD}=m_T$. Experimental data points beyond the pion endpoint are excluded due to the large uncertainties and small signals. The full radiative prediction therefore requires a substantial extrapolation beyond the fitted region. More precise measurements above the pion endpoint would probe a region where the modeled pion contribution is absent and could help constrain the magnetic interaction, provided the background, efficiency, and detector response are controlled.

\section{Conclusion}
\label{sec:conclusions}

We have performed a Bayesian calibration of the leading-order molecular decay model for the $T_{cc}^{+}$ using the measured charm-meson invariant-mass spectra. We compared two calibrations, one with fixed mass and one allowing the binding energy to vary. Both favor a negative mixing angle with approximately 98\% posterior probability under the symmetric angle prior, supporting a predominantly isoscalar molecular configuration. 

Allowing the mass to vary gives $B_0=0.541^{+0.184}_{-0.127}$ MeV, compared with the fixed reference value of $0.273$ MeV. This changes the extracted axial coupling and contact coefficients, while leaving the mixing-angle conclusion largely unchanged. Both calibrations describe the spectra reasonably within the assumed covariance, but the smaller residual in the free-mass calculation alone does not establish a model preference. The inferred binding remains conditional on the leading-order dynamics and the treatment of experimental effects.

Matching the calibrated parameters to the XEFT interactions gives order-one central values for the dimensionless contact coefficients at the chosen subtraction scale. The isoscalar contact is more tightly constrained than the isovector contact, whose distribution has long tails. The spectra also constrain combinations such as $Ng^2$ more strongly than the individual parameters. Broadening the magnetic prior leaves the mixing-angle result stable but substantially increases the uncertainty in $\beta$. Independent $D^*$ strong and radiative decay information could therefore improve the separate extraction of the couplings.

An important next step is to repeat both mass treatments using the NLO strong-decay calculation of Ref.~\cite{DaiNLO}, which includes pion-exchange loops, final-state rescattering, and additional contact interactions. This would test whether the inferred binding and coupling shifts persist beyond leading order. Applying these corrections requires a consistent extension to the charge-channel mixture used here and an appropriate treatment of the radiative contribution. Improved descriptions of constituent widths, detector response, efficiencies, and backgrounds would further strengthen the interpretation of the extracted mass.

Finally, only about half of the predicted radiative width lies within the fitted observation window. More precise measurements above the pion endpoint could isolate additional information on the radiative channel and magnetic coupling. Together with higher-order calculations and complementary decay data, these measurements would help turn the present molecular interpretation into a more precise determination of the underlying interactions.

\section*{Acknowledgments}
This work was supported by the grant DE-FG02-05ER41367 from the U.S. Department of Energy, Office of Science, Nuclear Physics. JR was supported by the U.S. Department of Energy through the Topical Collaboration in Nuclear Theory on Heavy-Flavor Theory (HEFTY) for QCD Matter under award no. DE-SC0023547.
\appendix

\bibliographystyle{JHEP}
\bibliography{references.bib}

@article{LHCbObservation,
 author = {{LHCb collaboration} and Aaij, R. and others},
 title = {Observation of an exotic narrow doubly charmed tetraquark},
 journal = {Nature Physics}, volume = {18}, pages = {751--754}, year = {2022},
 doi = {10.1038/s41567-022-01614-y}, eprint = {2109.01038}, archivePrefix = {arXiv}, primaryClass = {hep-ex}}

@article{LHCbStudy,
 author = {{LHCb collaboration} and Aaij, R. and others},
 title = {Study of the doubly charmed tetraquark {$T_{cc}^{+}$}},
 journal = {Nature Communications}, volume = {13}, pages = {3351}, year = {2022},
 doi = {10.1038/s41467-022-30206-w}, eprint = {2109.01056}, archivePrefix = {arXiv}, primaryClass = {hep-ex}}

@article{FHM,
 author = {Fleming, Sean and Hodges, Reed and Mehen, Thomas},
 title = {{$T_{cc}^{+}$} decays: Differential spectra and two-body final states},
 journal = {Physical Review D}, volume = {104}, pages = {116010}, year = {2021},
 doi = {10.1103/PhysRevD.104.116010}, eprint = {2109.02188}, archivePrefix = {arXiv}}

@article{DaiNLO,
 author = {Dai, Lin and Fleming, Sean and Hodges, Reed and Mehen, Thomas},
 title = {Strong decays of {$T_{cc}^{+}$} at {NLO} in an effective field theory},
 journal = {Physical Review D}, volume = {107}, pages = {076001}, year = {2023},
 doi = {10.1103/PhysRevD.107.076001}, eprint = {2301.11950}, archivePrefix = {arXiv}}

@article{DuThreeBody,
 author = {Du, Meng-Lin and Baru, Vadim and Dong, Xiang-Kun and Filin, Arseniy and Guo, Feng-Kun and Hanhart, Christoph and Nefediev, Alexey and Nieves, Juan and Wang, Qian},
 title = {Coupled-channel approach to {$T_{cc}^{+}$} including three-body effects},
 journal = {Physical Review D}, volume = {105}, pages = {014024}, year = {2022},
 doi = {10.1103/PhysRevD.105.014024}, eprint = {2110.13765}, archivePrefix = {arXiv}}

@article{GuoReview,
 author = {Guo, Feng-Kun and Hanhart, Christoph and Mei{\ss}ner, Ulf-G. and Wang, Qian and Zhao, Qiang and Zou, Bing-Song},
 title = {Hadronic molecules}, journal = {Reviews of Modern Physics}, volume = {90}, pages = {015004}, year = {2018},
 doi = {10.1103/RevModPhys.90.015004}, eprint = {1705.00141}, archivePrefix = {arXiv}}

@article{XEFT,
 author = {Fleming, Sean and Kusunoki, Masaoki and Mehen, Thomas and van Kolck, Ubirajara},
 title = {Pion interactions in the {$X(3872)$}}, journal = {Physical Review D}, volume = {76}, pages = {034006}, year = {2007},
 doi = {10.1103/PhysRevD.76.034006}, eprint = {hep-ph/0703168}, archivePrefix = {arXiv}}

@article{LyuLattice,
 author = {Lyu, Yan and Aoki, Sinya and Doi, Takumi and Hatsuda, Tetsuo and Ikeda, Yoichi and Meng, Jie},
 title = {Doubly charmed tetraquark {$T_{cc}^{+}$} from lattice {QCD} near physical point},
 journal = {Physical Review Letters}, volume = {131}, pages = {161901}, year = {2023},
 doi = {10.1103/PhysRevLett.131.161901}, eprint = {2302.04505}, archivePrefix = {arXiv}}

@article{Wesolowski,
 author = {Wesolowski, S. and Klco, N. and Furnstahl, R. J. and Phillips, D. R. and Thapaliya, A.},
 title = {Bayesian parameter estimation for effective field theories}, journal = {Journal of Physics G}, volume = {43}, pages = {074001}, year = {2016},
 doi = {10.1088/0954-3899/43/7/074001}, eprint = {1511.03618}, archivePrefix = {arXiv}}

@article{Furnstahl,
 author = {Furnstahl, R. J. and Klco, N. and Phillips, D. R. and Wesolowski, S.},
 title = {Quantifying truncation errors in effective field theory}, journal = {Physical Review C}, volume = {92}, pages = {024005}, year = {2015},
 doi = {10.1103/PhysRevC.92.024005}, eprint = {1506.01343}, archivePrefix = {arXiv}}

@article{NUTS,
 author = {Hoffman, Matthew D. and Gelman, Andrew},
 title = {The {No-U-Turn} sampler: Adaptively setting path lengths in {Hamiltonian Monte Carlo}},
 journal = {Journal of Machine Learning Research}, volume = {15}, pages = {1593--1623}, year = {2014},
 url = {https://jmlr.org/papers/v15/hoffman14a.html}}

@inproceedings{Turing,
 author = {Ge, Hong and Xu, Kai and Ghahramani, Zoubin},
 title = {Turing: A language for flexible probabilistic inference},
 booktitle = {Proceedings of the Twenty-First International Conference on Artificial Intelligence and Statistics},
 series = {Proceedings of Machine Learning Research}, volume = {84}, pages = {1682--1690}, year = {2018},
 url = {https://proceedings.mlr.press/v84/ge18b.html}}

@article{KaplanSavageWise,
  author  = {Kaplan, David B. and Savage, Martin J. and Wise, Mark B.},
  title   = {A New expansion for nucleon-nucleon interactions},
  journal = {Phys. Lett. B},
  volume  = {424},
  pages   = {390--396},
  year    = {1998},
  eprint  = {nucl-th/9801034},
  archivePrefix = {arXiv}
}

@article{PDG2024,
  author  = {Navas, S. and others},
  collaboration = {Particle Data Group},
  title   = {Review of particle physics},
  journal = {Phys. Rev. D},
  volume  = {110},
  pages   = {030001},
  year    = {2024}
}

@article{Wise1992,
  author  = {Wise, Mark B.},
  title   = {Chiral perturbation theory for hadrons containing a heavy quark},
  journal = {Phys. Rev. D},
  volume  = {45},
  pages   = {R2188},
  year    = {1992}
}

@article{BurdmanDonoghue1992,
  author  = {Burdman, Gustavo and Donoghue, John F.},
  title   = {Union of chiral and heavy quark symmetries},
  journal = {Phys. Lett. B},
  volume  = {280},
  pages   = {287},
  year    = {1992}
}

@article{Yan1992,
  author  = {Yan, Tung-Mow and Cheng, Hai-Yang and Cheung, Chi-Yee and Lin, Guey-Lin and Lin, Y. C. and Yu, Hoi-Lai},
  title   = {Heavy quark symmetry and chiral dynamics},
  journal = {Phys. Rev. D},
  volume  = {46},
  pages   = {1148},
  year    = {1992},
  note    = {[Erratum: Phys. Rev. D 55, 5851 (1997)]}
}

@article{Amundson1992,
  author  = {Amundson, James F. and Boyd, C. Glenn and Jenkins, Elizabeth E. and Luke, Michael E. and Manohar, Aneesh V. and Rosner, Jonathan L. and Savage, Martin J. and Wise, Mark B.},
  title   = {Radiative $D^*$ decay using heavy quark and chiral symmetry},
  journal = {Phys. Lett. B},
  volume  = {296},
  pages   = {415},
  year    = {1992},
  eprint  = {hep-ph/9209241},
  archivePrefix = {arXiv}
}

@article{Stewart1998,
  author  = {Stewart, Iain W.},
  title   = {Extraction of the $D^*D\pi$ coupling from $D^*$ decays},
  journal = {Nucl. Phys. B},
  volume  = {529},
  pages   = {62},
  year    = {1998},
  eprint  = {hep-ph/9803227},
  archivePrefix = {arXiv}
}
\end{document}